\documentclass[11pt,a4paper]{article}

\usepackage{iftex}
\usepackage{amsmath,amssymb,amsthm}
\ifPDFTeX
  \usepackage[T1]{fontenc}
  \usepackage[utf8]{inputenc}
  \usepackage{newtxtext}
  \usepackage{newtxmath}
\else
  \usepackage[no-math]{fontspec}
  \IfFontExistsTF{Times New Roman}
    {\setmainfont{Times New Roman}}
    {\setmainfont{texgyretermes-regular.otf}[
      BoldFont=texgyretermes-bold.otf,
      ItalicFont=texgyretermes-italic.otf,
      BoldItalicFont=texgyretermes-bolditalic.otf]}
  \usepackage[noOT1]{newtxmath}
\fi
\usepackage[margin=1in]{geometry}
\usepackage{microtype}
\usepackage{booktabs,tabularx,array}
\usepackage{enumitem,needspace,placeins}
\usepackage{graphicx,xcolor}
\usepackage{listings}
\usepackage[font=small,labelfont=bf]{caption}
\usepackage{cite}
\usepackage[hidelinks]{hyperref}
\hypersetup{
  pdftitle={A shared specification makes biological interactions traceable across scales in AI-generated crop models},
  pdfauthor={Sun Woo Chung},
  pdfsubject={Purpose-Driven Development of mechanistic crop models},
  pdfkeywords={mechanistic crop modeling, generative AI, multiscale physiology, root competition, model reduction, software verification}
}

\newcolumntype{Y}{>{\raggedright\arraybackslash}X}
\newcolumntype{L}[1]{>{\raggedright\arraybackslash}p{#1}}
\newcommand{\thd}[1]{{\bfseries#1}}
\newcommand{\tb}{\small\renewcommand{\arraystretch}{1.22}\setlength{\tabcolsep}{5pt}}
\newcommand{\id}[1]{\texttt{#1}}
\newcommand{\pdd}{Purpose-Driven Development}
\newcommand{\co}{CO\textsubscript{2}}
\newcommand{\umol}{\ensuremath{\mathrm{\mu mol}}}
\newcommand{\purpose}{\mathcal{P}}
\newcommand{\trace}{\ell}
\newcommand{\term}[1]{\par\smallskip\noindent\textbf{#1.}\enspace}
\newcommand{\eqn}[1]{Eq.~\eqref{#1}}

\newcommand{\doi}[1]{\href{https://doi.org/#1}{\nolinkurl{#1}}}

\theoremstyle{definition}
\newtheorem{proposition}{Proposition}
\newtheorem{definition}{Definition}
\newtheorem{corollary}[proposition]{Corollary}

\setlist{leftmargin=1.6em,itemsep=2.5pt,topsep=4pt,parsep=0pt}
\title{\bfseries A shared specification makes biological interactions\\
  traceable across scales in AI-generated crop models}
\author{Sun Woo Chung\\[4pt]
  \small Department of Horticulture, Chonnam National University\\
  \small Gwangju, Republic of Korea\\
  \small \href{mailto:sunwchung@jnu.ac.kr}{\texttt{sunwchung@jnu.ac.kr}}}
\date{December 13, 2026}

\begin{document}
\maketitle

\begin{abstract}
\noindent
A crop model developed with generative artificial intelligence (AI) may reproduce a reference calculation even if the program relies on physiological assumptions that the scientist did not intend. We examined what information a scientist needs to distinguish alternative formulations of a physiological process and which independent checks would reveal a change in formulation during code generation. We propose Purpose-Driven Development (PDD), in which the scientist and the coding agent share a specification of the research question, biological mechanisms, computational procedures, and supporting evidence. For a given question, a review document contains sufficient information if and only if all admissible formulations consistent with the document give the same answer. We derived separate conditions for updating a summary of the model state over successive time steps and for verifying that the program implements the approved specification. In two hypothetical canopies with equal initial rates of \co{} uptake, a uniform 10\% increase in Rubisco capacity under otherwise fixed conditions resulted in gains of 1.0 and 0.6~\umol{} \co{} s$^{-1}$. The leaf class in which Rubisco limited photosynthesis differed between the two canopies. In a four-tree example with equal sharing of accessible water, uptake per tree differed between two patterns of root access only when one tree was active. We provide three machine-readable specifications with calculations that a reviewer can repeat independently. Whether these analytical criteria improve scientific review, code generation, or field predictions remains to be evaluated empirically.
\end{abstract}

{\small\noindent\textbf{Keywords}\quad mechanistic crop modeling, generative AI, multiscale physiology, root competition, model reduction, software verification
\par}

\section{Introduction}\label{sec:intro}
When a crop scientist uses generative artificial intelligence (AI) to develop a mechanistic model, several equations or computational procedures may fit the description given to the coding agent~\cite{gupta}. Two such formulations may give the same estimate under the conditions used to evaluate the model but differ in their response to a change in a crop trait or in the environment. How can the scientist distinguish these formulations during review and independently verify which one the agent implemented?

The importance of a particular assumption depends on the intended use of the crop model~\cite{thornley,building}. In wheat, variation in model structure and parameter values led to different projections of yield responses to climate change even among models that reproduced observed grain yields~\cite{asseng}. In multiscale crop models, the scientist must also decide which information to retain when combining the contributions of cells, organs, and whole plants~\cite{plant}. For instance, the total rate of canopy photosynthesis alone does not indicate which leaves are limited by Rubisco capacity. This information may be needed to estimate the response of the canopy to an increase in enzyme capacity.

Raihauti et al.~\cite{rai} used large language models to extract information on input and output variables from the source code of crop model components. Fachada et al.~\cite{fachada} generated programs from a common description of an agent-based model and compared their outputs with those of a reference program. Other studies have addressed expert review of AI-generated equations and documentation of the sources of parameter estimates~\cite{qsp,maple}. A description prepared from the completed program, however, may repeat an assumption introduced during coding. It remains unclear how to determine, before code generation, which details of a physiological process must be available for review and which calculations would provide an independent check on its implementation.

In the present study, we propose \pdd{} (PDD), in which the crop scientist and the coding agent work from a common specification. The scientist specifies the biological question and the alternatives to be distinguished. The agent proposes parameters, equations, and computational procedures for review. The scientist evaluates the evidence for each choice, and the agent implements the approved formulation. We derived criteria for determining whether the review document distinguishes formulations that give different answers to the question. We then examined which changes in conditions or intermediate values would reveal the difference in the program.

We derived analytical results for the response of canopy photosynthesis to increased Rubisco capacity and for competition for water among trees with fixed root access. Examples of stomatal regulation, fruit growth, microbial nitrogen turnover, and garlic development illustrate the roles of signaling, transport, and the order of calculation. The criteria also apply to programs written by humans.

\section{From descriptions of crop models to scientific review}\label{sec:related}
\subsection{What existing representations already provide}
The purpose of a crop model has long guided the selection of crop processes, calibration data and evaluation criteria~\cite{ad12,building}. The purpose, patterns and scheduling of processes are recorded in the Overview, Design concepts and Details protocol (ODD), while the development and evaluation of the model are documented in TRACE~\cite{odd,trace}. In Formal ODD (FODD), parts of the model description are sufficiently precise for code generation~\cite{fodd}. Experiments in which several language models were given the same ODD specification illustrate the separate problem of reproducing model behavior across implementations~\cite{fachada}.

Several approaches to crop modeling are particularly useful in this respect. Cropbox derives computational dependencies from declarations, Crop2ML represents reusable components and supports transformation between implementations, and BioCro separates model equations from numerical integration~\cite{cropbox,crop2ml,crop23,biocro}. These distinctions enable a reviewer to identify a rate, a solver and a state update separately. In systems biology, the Systems Biology Markup Language (SBML) distinguishes between the triggering and execution of an event, while SED-ML records how a model is used in a computational experiment~\cite{sbml,sedml}. Each distinction may be important during a change in developmental stage.

Biological interactions and the order of calculation have also been addressed separately. In XL and GroIMP, competition for light among trees is represented using relational growth grammars~\cite{gro}. PlantBiophysics.jl uses PlantSimEngine to resolve dependencies among scales, including explicit calls for iterative coupling~\cite{vezy}. A root may draw from a soil layer and a leaf may belong to a tree, whereas a calculation may require a value from another equation. Thus, the biological relationship and the order of evaluation may require separate records.

\subsection{What generative AI changes}
In translating an incomplete model description, a coding agent may supply a default that is biologically plausible but alters the intended hypothesis. In quantitative systems pharmacology, QSP-Copilot presents proposed mechanisms and equations for expert approval~\cite{qsp}. MAPLE records parameter provenance and reports changes made during review in both the choice of the forward model and its inputs~\cite{maple}. KinModGPT uses a readable intermediate language to construct kinetic models~\cite{kinmod}. Sen Gupta~\cite{gupta} describes scientist-led conceptual modeling, the translation of an AI-generated formulation back into natural language and the use of independent checks. These studies provide precedents for human review and structured generation.

How a crop scientist can determine the sufficiency of a given review record remains unresolved. Table~\ref{tab:background} summarizes the types of evidence that could lead to rejection of an apparently acceptable result. For example, although the units of a rate may be correctly reported, it may be unclear whether the rate was expressed per unit leaf area or per unit ground area. Similarly, the nitrogen balance may be closed without any indication in the summary of which crop received the nitrogen. The importance of each omission depends on the physiological question.

\begin{table}[htbp]
\caption{What a crop scientist can infer from different kinds of evidence. Each row concerns one possible use of the evidence.}\label{tab:background}
\centering\tb
\begin{tabularx}{\linewidth}{@{}L{.24\linewidth}YY@{}}
\toprule
\thd{Evidence available}&\thd{Question it can address}&\thd{Additional distinction to inspect}\\\midrule
Process description and schedule~\cite{odd,sbml} & When does the model recognize a transition? & Which rates see the changed flag on that date?\\
Component declaration~\cite{cropbox,crop2ml} & Which inputs does the equation require? & Do area and time refer to the same biological support on each side of the interface?\\
Parameter record~\cite{maple} & Which estimate entered the program? & Was the estimate fitted to the trait to which it is now applied?\\
Code generated from a specification~\cite{fodd,drasil} & Which declared relationship was translated? & Did the specification itself retain the scientific choice at issue?\\
Evaluation against observations~\cite{trace,sargent} & How well were measured quantities reproduced? & Could alternative internal processes give the same observations?\\
\bottomrule
\end{tabularx}
\end{table}

\subsection{Ideas adapted from other disciplines}
One question in database theory is whether a view contains sufficient information to determine the answer to a query~\cite{nash}. In control theory, a related question is whether a common future input can distinguish two states~\cite{sontag}. Program refinement and translation validation relate a concrete computation to an abstract description and check individual translations~\cite{refine,translation}. Test cover and mutation testing address the selection of observations that distinguish among alternatives~\cite{cover,mutation}. In the present study, we apply these results at different steps in the same crop modeling problem. The resulting distinctions apply equally to a model written by a person. Perturbations and observations have also long been selected to discriminate among dynamic biochemical models~\cite{skanda}. In our case, alternative models may arise during translation. The evidence required to detect an unrecorded change in the units of a rate differs from that required to detect a change in the roots reaching a given soil volume.

\section{A common specification for scientists and coding agents}\label{sec:spec}
\subsection{Purpose determines the questions}
A scientist studying Rubisco may be interested in both the rate of canopy assimilation at noon and the change in this rate with an increase in catalytic capacity. An area-averaged measurement may be sufficient to determine the former but insufficient to determine the latter. We use the term \emph{Purpose Card} for a versioned, structured statement of the model and the evidence needed to examine it.

\begin{definition}[Specification]\label{def:card}
A card is a tuple $s=(\purpose,M,\Pi,E)$ with the following contents.
\begin{enumerate}[label=\arabic*.]
\item The purpose $\purpose=(D,C,V,R)$ specifies the decision or scientific question $D$, the criterion $C$ for an adequate answer, the domain $V$ of contexts, histories and permitted interventions, and constraints $R$ on interpretation, measurement or cost.
\item The mechanism $M=(X,U,\Theta,F,\mathcal G)$ declares the state and its initialization, the driving inputs and when they become available, the parameters, the process relations and a typed graph of biological interactions. Each quantity has a physical unit and a biological referent.
\item The procedure $\Pi$ specifies when to read and update a state, how to combine biological units, how to solve coupled processes and when events take effect.
\item The evidence $E$ links each scientific choice to its source or explicit assumption, scope, alternatives, review status and verification requirement. For an accepted decision the record identifies the responsible scientist and the version to which acceptance applies. Proposed examples have no such approval.
\end{enumerate}
\end{definition}

The scientist derives a set $Q_{\purpose}$ of questions about the model from $\purpose$. Examples of such questions include which trait was used to estimate a parameter, whether a rate is calculated using a pre-transition state and where the limiting process is determined in the model. Each question requires an answer format and a method of obtaining the answer. For example, a model used at the beginning of a day must specify how the environmental inputs for that day are obtained, whereas observations for the entire day may be used in a retrospective calculation. Thus, the two uses require different input contracts.

\subsection{Quantities at biological interfaces}\label{sec:interfaces}
The unit of a quantity describes its dimensions, while its \emph{support} specifies the physical entity, region or interval to which its value refers. Although fluxes expressed per square meter of one-sided leaf area and per square meter of ground have the same dimensions, different weights are required for the two fluxes in a carbon balance. We assign to each symbol $y$ a record
\[
 \tau(y)=(\text{value type},\ \text{unit},\ \text{biological entity},\
             \text{support},\ \text{time or phase}).
\]
This record distinguishes a total from a density, a single cell from a population of cells and a rate evaluated before an event from the same rate evaluated after the event. The record for a parameter also specifies the trait used to estimate the parameter, the target trait and the population to which the estimate applies. When the two traits differ, the transfer of the estimate is recorded on the card as a separate assumption.

For an interface from units $i$ and a parent $p$, the modeler specifies the contributing units $I_p$, their weights $w_{pi}$, the map $B_p$ applied to their values and any conditions supplied by the parent. An extensive total is additive over disjoint parts, whereas a density for the parent requires the corresponding denominator. A nonlinear response may have to be evaluated locally before the individual contributions are added. Similarly, local conditions may have to be determined before a coupled flux can be calculated. The choice of procedure has physiological consequences whenever it alters resource access, exposure or feedback.

For a summary $B_p(x)$ of the lower-level configuration $x$ and a target quantity $T_p(x)$, aggregation is sufficient for this target if a reconstruction $g_p$ satisfies
\begin{equation}
                     T_p(x)=g_p(B_p(x))\qquad \text{for every admissible }x .
 \label{eq:aggregation}
\end{equation}
A summary sufficient for one target may be insufficient for another. We examine this difference in Section~\ref{sec:carbon} in relation to baseline assimilation and a change in Rubisco capacity.

\subsection{Which biological relationships must be explicit?}\label{sec:graph}
We represent the structure of the interactions as
\[
  \mathcal G=(\mathcal N,\mathcal H,\mathcal T,\mathcal S,\mathcal R).
\]
The finite set of nodes $\mathcal N$ includes the organs, individuals and environmental compartments resolved by the question. A group may be represented by a single node if the proposed grouping satisfies the relevant sufficiency test. The following four relations distinguish the operations a coding agent may have to implement.

\begin{description}[style=nextline,leftmargin=1.25em]
\item[Composition $\mathcal H$.] A leaf belongs to a plant and contributes to its foliar exchange. A membership record gives the fraction or weight used at a particular boundary. A leaf may also belong to a sunlit class. Adding both views to the same total counts its uptake twice.
\item[Transport $\mathcal T$.] A directed record specifies the donor, recipient, substance, unit, time interval and law for the transferred amount. If the transit time matters for the balance, the material in transit has its own stock.
\item[Signaling $\mathcal S$.] A record names the emitter, receiver, signal, response variable, timing and evidence. A transported peptide may have both a mass transfer and a regulatory effect. Its mass, if tracked, enters the balance once. The receiving response has its own units.
\item[Access $\mathcal R$.] Each resource compartment is linked to its set of potential users. The record states the joint allocation law and limits on supply and uptake. Competition can emerge from overlapping access. Transferring an additional amount between competitors would require a separate physical mechanism.
\end{description}

These relations may extend across organizational boundaries, as when plants in different rows share a volume of soil. Each environmental variable has a specified role. Incident radiation or rainfall may serve as an external forcing, while irrigation may be prescribed or determined by a controller using a sensor reading. Soil storage, microbial biomass, and local humidity may be treated as states and updated. The questions that can be addressed regarding changes in canopy density depend on whether humidity is prescribed as a time series or calculated from transpiration.

\term{Accounting rule}
For a given conserved constituent, we denote the amounts in mutually exclusive compartments by a vector $m$. In the incidence matrix $D$ of internal transfers, each column has a $-1$ for the donor and a $+1$ for the recipient. With nonnegative amounts $f$ transferred during one interval and signed boundary amounts $b$,
\begin{equation}
 m^+=m+D f+b,\qquad m^+\ge0,\qquad
 \mathbf1^\top(m^+-m)=\mathbf1^\top b .
 \label{eq:balance}
\end{equation}
The last equality follows from $\mathbf1^\top D=0$. All terms are expressed in the same units of amount. Thus, a rate must be integrated and an area density multiplied by its support. For reactions involving a change in chemical form, a conserved elemental basis or explicit stoichiometry is required. Although the identity provides a check on the totals, it cannot, by itself, indicate whether the transferred amount reached the intended recipient.

\subsection{A restricted language for a model step}
We restrict the formal core to deterministic steps. Let $r$ denote an input, parameter or versioned state, $a$ a constant with its unit, and $f$ a registered operator with a type signature, domain and mathematical definition. Expressions $e$ and statements $w$ are of the following forms
\begin{align*}
 e &::= r\mid a\mid f(e_1,\ldots,e_k)\mid\mathrm{if}(e_b,e_1,e_2),\\
 w &::= y^{v}\gets e\mid\mathrm{emit}(q,e).
\end{align*}
Of two compatible expressions, only the one selected by a Boolean guard is evaluated. Each version $v$ of an assigned symbol has one definition. Multiple emissions are indexed by question and time. The second statement records the value of an expression for question $q$. Addition requires compatible supports and units, and a reduction specifies its index set, weights, normalization and treatment of missing observations. Operators include named kinetic laws and functions such as the exponential function, which requires a dimensionless argument.

In the graph of computations, there is one vertex for each definition and one edge for each read of a defined value. A feedback loop in $\mathcal G$ may extend across a time boundary or require a joint solution within a step. When simultaneous exchange is intended, introducing a lag of one step changes the biological hypothesis. An opening event produces $x_t^+$ from $x_t$ and the inputs available at that time. Rates calculated in parallel read this common state, whereas a rate calculated sequentially must specify the intermediate version it reads. Depending on the allocation law, joint resource constraints are applied to rates before integration or to amounts for the interval before the transfers are committed. Closing events act on the provisional integrated state. Reporting has no effect on the next state unless an explicit update assigns it one.

The graph within each phase is finite and acyclic. A coupled component may be represented by a single vertex if its solution rule is deterministic, single-valued and terminating on the stated domain. This requires a rule for selecting among multiple roots and a specified response to solver failure. Events with conflicting effects follow a specified order of priority. Given initialized inputs and total deterministic operators, the results are the same for all topological orders of evaluation. Since the values at a vertex are fixed as soon as those at its predecessors are fixed, all outputs are determined by induction along the order. In floating-point arithmetic, the order of reduction may need to be specified.

When a scientific choice is omitted, a set of possible completions remains. If two completions yield different answers to a question in $Q_{\purpose}$, the agent returns the alternatives for review. If all the completions considered agree, the reviewer records the scope of this equivalence. An unresolved domain error, a duplicate state definition or a missing input for which no handling rule is specified prevents execution of the affected step.

\section{Human decisions and the work of the agent}\label{sec:roles}
\begin{figure}[htbp]
\centering
\includegraphics{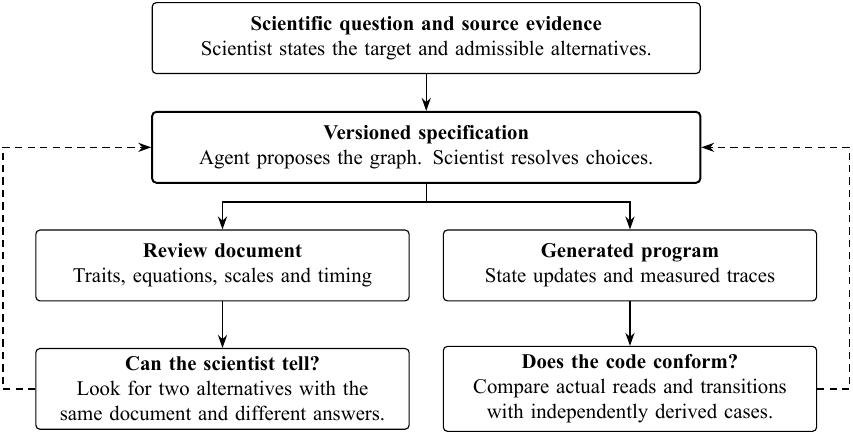}
\caption{Two routes for reviewing one specification. A hidden distinction calls for revising the document or the specification. A discrepancy in the program calls for locating the offending translation or reopening a scientific choice. Dashed lines indicate a return to review.}\label{fig:process}
\end{figure}

The scientist determines which traits, stages, interventions, interactions and scales are relevant (Figure~\ref{fig:process}). The agent extracts candidate parameters and relations, indicates where their interpretation is uncertain and proposes a dependency graph. Once the scientist has approved the relevant choices, the agent can generate the implementation. In the present study, we use the term \emph{machine-readable} in the limited sense that a tool can parse the declarations, resolve their references, check their types and list the missing fields. How well a language model performs these tasks is an empirical question.

\subsection{Independent evidence at each change}
The modeler records each choice as proposed, accepted, rejected or deferred, together with the evidence and the reason for the decision. During code generation, each accepted entry is mapped to the constants, expressions and state reads that implement it. A forward check examines whether any requirements have been omitted, while a reverse check examines whether the agent has introduced new scientific constants, caps, branches or delays. For root uptake, the reverse check concerns which roots could withdraw water from each pool, whether inactive roots are included in a denominator and where the unclaimed water goes. A biological citation is required for a temperature threshold applied in a loop but is unnecessary for the loop index.

The independence of a check depends on the source of the expected result. A program and its tests may contain the same error if both are derived from an incomplete description~\cite{oracle}. A reviewer can derive a boundary condition directly from an equation, examine a source table or compare a change in state with a separately specified balance. The agent's description of its calculation provides a starting point for inspection. To establish which calculations were performed, the reviewer requires access to the evaluated expressions through inspection, independent instrumentation or a verified transformation. In the absence of such access, the corresponding question remains unresolved.

\subsection{A concrete review decision}
In accounting for competition, an agent might give the first tree listed in an input file priority in water uptake. The scientist must determine whether the evidence supports priority, a joint allocation or a different hydraulic model. To examine the effect of row order, the input rows are rearranged, keeping each record associated with its tree identifier. If row order confers no priority, the result for each identifier should remain unchanged. An unintended dependence on loop order may thus be detected. Symmetric pooling of disjoint soils cannot be detected in this way and requires a different check (Section~\ref{sec:trees}).

When instructed to use a measured emergence date if available, a coding agent could apply the observation at the beginning of that date, estimate emergence at the end of a day when an accumulated index reaches one, or leave emergence unresolved. Depending on the procedure, a day's progress toward leaf appearance may be permitted or suppressed. The scientist must specify which observations are available at the time of use and which rate first reads the changed flag. The alternatives and their consequences should be shown in the review document before approval is requested. Studies of human--AI decisions indicate that a persuasive explanation can increase the acceptance of erroneous advice~\cite{bansal,forcing}. Whether this presentation aids crop scientists remains to be determined empirically.

\section{Conditions for review and implementation}\label{sec:conditions}
\subsection{When the information is sufficient}
Let $\mathcal A$ denote the class of candidate specifications for a given purpose and interface. The quantities, equations, schedules and source evidence available to the reviewer are included in the review document $H(s)$. An opaque version identifier does not constitute a scientific explanation. A question $q$ concerns what is asserted in a candidate specification. For example, the trait used to estimate a temperature coefficient can be identified, whereas additional observations are required to determine whether the coefficient is applicable to another cultivar.

\begin{proposition}[Information sufficient for a question]\label{prop:review}
For every $q\in Q_{\purpose}$ there is a function $g_q$ on $H(\mathcal A)$ with $q=g_q\circ H$ if and only if
\begin{equation}
 \forall s,s'\in\mathcal A,\qquad
 H(s)=H(s')\ \Longrightarrow\ q(s)=q(s')\quad\text{for all }q\in Q_{\purpose}.
 \label{eq:det}
\end{equation}
\end{proposition}
\begin{proof}
Composition gives necessity. Conversely, for any attainable document $h$, take a candidate $s$ with $H(s)=h$ and set $g_q(h)=q(s)$. The implication makes the assignment independent of the choice of $s$.
\end{proof}

This is the determinacy condition for a view~\cite{nash}. For example, we consider whether two admissible sources could be confused if the field specifying the fitted trait were deleted and all other fields remained unchanged. If a remaining field determines the answer, deletion of the fitted-trait field has no effect on the answer to that question. If the answer is lost, the information should be restored or an equivalent source made available to the reviewer. The existence of a function does not establish that a reviewer can use it efficiently. For scientific review, we ask for a written recovery rule, such as a calculation or an instruction to examine a specified row of a parameter table.

The same argument applies to \eqn{eq:aggregation} when the lower-level configurations are taken as candidates and the quantities passed across the scale boundary as the view. In this case, the loss of information concerns the physical system. Once two configurations are represented by a common summary, a subsequent calculation based on that summary alone cannot recover different correct answers for the two configurations.

\subsection{When a summary can be updated after an intervention}\label{sec:closure}
Determining the current output and determining the subsequent response are two distinct questions. We consider the exact reduction of a deterministic model in relation to lumping in kinetics~\cite{lump} and the role of allowed interventions in causal abstraction~\cite{abstract}. The state $x$ includes soil stores, the history required for delays and admissibility, the clock and any fixed attributes that differ among candidates, including access to resources. The set of admissible actions $\mathcal D(x)$ includes ordinary environmental inputs. Each action $a$ has an agreed meaning common to the candidates and specifies what is changed, held fixed or recomputed. The subsequent state and the readings required during the step are denoted by $F_a(x)$ and $O_a(x)$, respectively.

\Needspace{13\baselineskip}
\begin{proposition}[Exact update of a retained summary]\label{prop:closed}
A summary $B(x)$ admits a deterministic reduced rule that recovers the admissible actions, the requested readings and the next summary on its reachable domain if and only if $B(x)=B(x')$ implies
\begin{align}
 \mathcal D(x)&=\mathcal D(x'),\label{eq:acts}\\
 O_a(x)&=O_a(x'),\qquad B(F_a(x))=B(F_a(x')) \quad
                    \text{for every }a\in\mathcal D(x).\label{eq:closure}
\end{align}
The reduced rule then reproduces these readings along every finite admissible sequence.
\end{proposition}
\begin{proof}
A deterministic rule on one summary must give the same answers for every state it represents. Conversely, choose a representative of each attainable summary and evaluate the three objects there. Equations~\eqref{eq:acts} and~\eqref{eq:closure} make all three definitions independent of that choice. Applying the rule once preserves the next summary, so induction gives the sequence result.
\end{proof}

We require that the particular summary retained in the model be updated. A still smaller model with only a constant output might never require reconstruction of this summary. When an intervention targets a named tree, the reduced model needs a way to interpret that identity. Averaging over a field and implicitly applying the intervention to all trees in the field changes the question. A single pair of states and one action may reveal a failure, whereas agreement in a finite number of such checks generally leaves other pairs unresolved.

\subsection{Conformance of a generated step}
Let $F_s(x,u)$ denote the complete update specified for biological state $x$ under input $u$, and $G_c(z,u)$ one update of program state $z$. The program state is interpreted in terms of the biological representation by means of a map $\alpha$. A trace $\trace_s$ records the events, branch outcomes, rates or versioned reads required for the questions under consideration. The corresponding program trace $\trace_c$ has the same units, clock and interpretation. Such a trace can be considerably smaller than the complete history of executed instructions.

\Needspace{13\baselineskip}
\begin{proposition}[A sufficient condition for conformance]\label{prop:step}
Assume exact arithmetic, aligned step boundaries and common input semantics, including an agreed implementation of every permitted intervention. Suppose both updates terminate deterministically. If the initial states correspond and, for every reachable $z$ and admissible input $u$,
\begin{align}
 \alpha(z_0)&=x_0, \nonumber\\
 \alpha(G_c(z,u))&=F_s(\alpha(z),u),\label{eq:step}\\
 \trace_c(z,u)&=\trace_s(\alpha(z),u),\label{eq:trace}
\end{align}
then biological states at step boundaries and selected traces agree along every finite admissible input history.
\end{proposition}
\begin{proof}
The initial relation gives the first boundary. If the states correspond at one boundary, \eqn{eq:step} establishes correspondence at the next. Equation~\eqref{eq:trace} gives the intervening record. Induction proves the claim.
\end{proof}

Different internal representations are permissible under this form of refinement argument~\cite{refine}. For example, when a real accumulator is represented by an integer and a remainder, both must be accounted for in the mapping. The order in which a reaction and an aggregation occur need be recorded explicitly only when the order itself is relevant to the question. An algebraically equivalent optimization may be acceptable if all required quantities are preserved. Agreement between numerical trajectories, however, cannot establish source attribution. The obligations to be met are specific to each translation~\cite{translation}.

\subsection{Choosing checks before generation}\label{sec:testcover}
For a finite set of candidates, we list the pairs $(a,b)$ for which the answers differ. Each possible observation $e$ corresponds either to a field in the document or to a specified reading for a given input history. We define
\[
 M_{(a,b),e}=\mathbf 1\{e(a)\ne e(b)\}.
\]
The selected columns are sufficient if and only if each of the listed rows contains a 1 in at least one of these columns. The two candidates in an uncovered row remain indistinguishable, whereas the vector of selected answers determines the target when all rows are covered (Proposition~\ref{prop:review}). For nonnegative additive costs $c_e$, a least-cost selection is a solution to the test cover problem~\cite{cover}
\[
       \min_{v\in\{0,1\}^{m}} c^\top v
       \qquad\text{subject to}\qquad Mv\ge\mathbf 1 ,
\]
where $m$ is the number of available observations. A separate cost model is required when setup costs are shared.

When the purpose is to reject specific departures from an approved model, the reviewer may retain only those pairs that include the approved model. Identification of an unknown member of the candidate set requires all relevant pairs. A row consisting entirely of zeros indicates the need for a different input, an additional observation or a more limited question. A finite list of detectable changes cannot certify an unrestricted program. We distinguish among a proof under explicit assumptions, agreement for designated cases, a counterexample and an unresolved obligation.

For a measured scalar with bounded absolute uncertainty $\epsilon$, two possible readings are robustly separable if the difference between the predicted values exceeds $2\epsilon$ in absolute value. For a guard $g\ge0$ with an error bound of $|\widehat g-g|\le\epsilon$, the branch is preserved when $|g|>\epsilon$~\cite{guard}. The event itself should be checked near a developmental threshold, since a small local error in the rate provides no general bound on the date of a subsequent transition.

\FloatBarrier
\section{From enzyme activity to carbon uptake across a farm}\label{sec:cases}
\subsection{A common basis for adding local contributions}\label{sec:carbon}
\begin{figure}[htbp]
\centering
\includegraphics{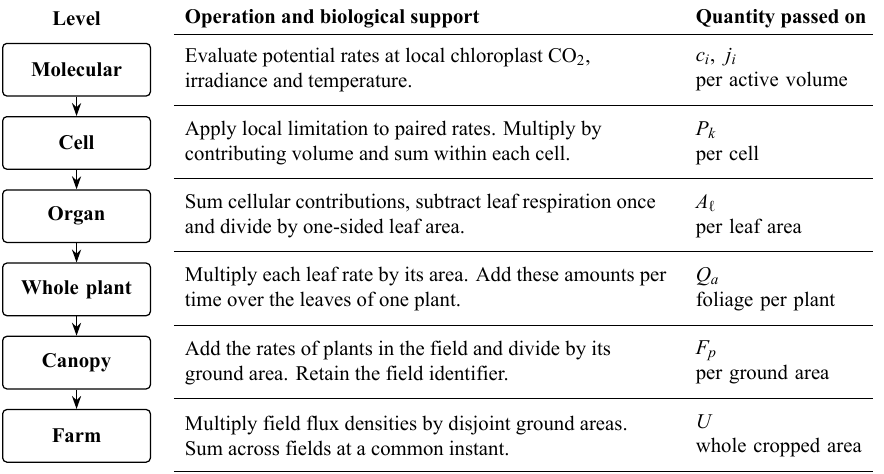}
\caption{An explicit route from biochemistry to the farm for one target. Arrows show accounting after local conditions have been determined. Light, water supply and diffusion can impose constraints in the opposite direction. A study of altered enzyme capacity also needs the information in \eqn{eq:threshold}.}\label{fig:scales}
\end{figure}

We trace a single quantity from molecules through cells, leaves, individual plants and canopies to fields and a farm (Figure~\ref{fig:scales}). Although processes at these levels are already linked in multiscale crop models~\cite{plant}, the intermediate quantities that can be omitted depend on the question under consideration. For example, a model based on measured leaf flux can omit the cellular calculation when the current canopy flux is of interest. A change in the activity of a specific enzyme raises a different question.

In rice, the eLeaf model combines three-dimensional anatomy, light transport, \co{} diffusion and metabolism in mesophyll cells~\cite{rice}. In soybean, He et al.~\cite{he} coupled photosynthetic kinetics to BioCro and represented sunlit and shaded foliage in different layers of the canopy. In their study of rice using GECROS, Yin and Struik~\cite{yin} related photosynthesis to water supply, which was prescribed with the soil module decoupled. At the farm level, estimates of nutrient supply and uptake in individual fields have been combined by area weighting~\cite{farm}. Based on these examples, we derived a single sequence of calculations for instantaneous net \emph{foliar} \co{} uptake over the cropped area. Broader inferences concerning carbon or yield would require consideration of respiration outside the leaves, changes in storage, allocation to harvestable organs and losses.

\term{Molecular rates and cellular conditions}
We consider the two-limitation, steady-state form of C$_3$ photosynthesis~\cite{fvcb,depury}. For a photosynthetically active volume element $i$ within a cell, the two potential rates of \co{} assimilation before day respiration are expressed as
\begin{equation}
 c_i=k_{\mathrm{cat},i}E_i
       \frac{C_{\mathrm{c},i}-\Gamma_i^*}{C_{\mathrm{c},i}+K_{c,i}(1+O_i/K_{o,i})},
 \qquad
 j_i=\frac{J_i(C_{\mathrm{c},i}-\Gamma_i^*)}{4(C_{\mathrm{c},i}+2\Gamma_i^*)}.
 \label{eq:fvcb}
\end{equation}
Here, $C_{\mathrm{c},i}$ is the chloroplastic \co{} partial pressure, $O_i$ is the oxygen partial pressure, $\Gamma_i^*$ is the \co{} compensation point in the absence of day respiration, and $K_{c,i}$ and $K_{o,i}$ are Michaelis constants expressed on compatible pressure bases. Volumetric carboxylation capacity is the product of the concentration of active Rubisco sites $E_i$ and catalytic turnover $k_{\mathrm{cat},i}$. Electron transport $J_i$ is expressed per unit of the same active volume. Both potential rates are expressed in \umol{} \co{} m$^{-3}$ s$^{-1}$, whereas a direct comparison of raw electron transport and carboxylation capacity would involve different quantities.

In this local formulation, we assume the indicated electron stoichiometry, a sharp minimum of the two potential rates and nonlimiting triose phosphate utilization. Since volumetric inputs are required, a gas-exchange estimate of $V_{\mathrm{cmax}}$ per unit leaf area cannot be used directly as a volumetric rate in a cell. Conversion of the estimate would require the active volume per unit leaf area and an assumption concerning the distribution of activity. In a coupled calculation, light and diffusion determine $J_i$ and $C_{\mathrm{c},i}$ jointly with the local sinks. We assume that a consistent local solution has already been obtained for the accounting that follows.

The direction of information flow is important in this calculation. Irrigation can alter stomatal conductance through changes in soil water availability~\cite{yin}. At a given external \co{} concentration, changes in stomatal conductance affect the supply of \co{} to the sites of carboxylation. Shading within the canopy also affects the light available for electron transport~\cite{he}. Thus, a specification for comparing irrigation schedules must indicate how these conditions are updated and when local exchange is recalculated. The response cannot be determined by summing previously calculated rates.

\term{Cells, leaves, individual plants and canopies}
Let $v_i$ denote the volume of disjoint element $i$ in cell $k$. For a leaf or representative leaf patch $\ell$ with a one-sided area of $S_\ell>0$, let $R_\ell$ denote its total rate of day respiration. At steady state, with negligible change in internal \co{} storage and no unaccounted boundary exchange,
\begin{equation}
 P_k=\sum_{i\in k} v_i\min(c_i,j_i),\qquad
 A_\ell=\frac{\sum_{k\in\ell}P_k-R_\ell}{S_\ell}.
 \label{eq:cell}
\end{equation}
The contribution of each cell is expressed in \umol{} \co{} s$^{-1}$ in the first sum, and the second expression gives net exchange per unit leaf area. Since the projected areas of cells within a leaf can overlap, the denominator would change if these areas were summed as though they occupied separate portions of the leaf.

For each plant $a$ in field $p$, the contributions of the individual leaves $\ell$ are summed to obtain the foliar rate $Q_a$. The plants are assigned to fields with disjoint ground areas $G_p>0$. Each plant is assigned to a single accounting unit, even when its crown extends beyond the boundary of that unit. At the same instant,
\begin{equation}
 Q_a=\sum_{\ell\in a} S_\ell A_\ell,\qquad
 F_p=\frac{\sum_{a\in p}Q_a}{G_p},\qquad
 U=\sum_pG_p F_p,\qquad
 \overline F=\frac{U}{\sum_pG_p}.
 \label{eq:farm}
\end{equation}
An equivalent calculation can be made by partitioning the leaves in each field into classes $h$ with similar exposure. If $L_{ph}$ is the leaf area of each class divided by $G_p$ and $\overline A_{ph}$ is its leaf-area-weighted mean rate, then $F_p=\sum_h L_{ph}\overline A_{ph}$. This calculation merely regroups the same leaves, whose irradiances may be affected by neighboring crowns on the other side of a field boundary.

Both $F_p$ and $\overline F$ are expressed per unit ground area, whereas $U$ is the instantaneous foliar uptake over the farm in \umol{} \co{} s$^{-1}$ when $G_p$ is in m$^2$. Multiplying $F_p$ by the leaf area index would count leaf area twice. For fields of 1 and 3 ha with net rates of 20 and 8 \umol{} m$^{-2}$ s$^{-1}$, respectively, $\overline F=11$ and $U=0.44$ mol s$^{-1}$. The unweighted mean of the two rates is 14. These illustrative rates also allow a check of hectare conversion. Daily amounts are obtained by integrating the instantaneous fluxes over time.

\subsection{Pooling local photosynthetic rates}\label{sec:gap}
De Pury and Farquhar~\cite{depury} applied the limiting process separately to sunlit and shaded foliage, while Chen et al.~\cite{chen} examined the effects of spatial variation and correlation in photosynthetic capacities on leaf responses. Heterogeneity both within a leaf and in a canopy can alter the point at which a process limits assimilation. We use this physiological relationship to derive an exact criterion for review. The positive conversion factors in Figure~\ref{fig:scales} are combined into weights $w_i$ to express each local contribution on the selected output basis. To express the same sum in fewer terms, we group the leaves in field $p$ by class $h$ with a one-sided leaf area index $L_{ph}$ and select a representative with an area $S_{ph}$ and a day respiration rate $R_{ph}$. We assume that the representative reproduces the class mean exactly for the question under consideration. Substitution of \eqn{eq:cell} into \eqn{eq:farm} gives
\begin{equation}
 w_i=\frac{G_pL_{ph}}{S_{ph}}v_i,\qquad
 U=\sum_i w_i\min(c_i,j_i)-
    \sum_{p,h}\frac{G_pL_{ph}}{S_{ph}}R_{ph}.
 \label{eq:weight}
\end{equation}
The ratio $G_p L_{ph}/S_{ph}$ represents the number of representative leaf equivalents. Thus, the weight $w_i$ is an active volume. Since respiration is held constant between the two calculations, the respiration terms cancel.

\Needspace{10\baselineskip}
\begin{proposition}[Pooling two limiting rates]\label{prop:gap}
For fixed local rates and positive weights, define $C_\Sigma=\sum_i w_i c_i$, $J_\Sigma=\sum_i w_i j_i$ and $D_\Sigma=\sum_i w_i|c_i-j_i|$. The excess obtained by choosing the limiting rate after pooling is
\begin{equation}
  \min(C_\Sigma,J_\Sigma)-\sum_i w_i\min(c_i,j_i)
   =\frac{D_\Sigma-|C_\Sigma-J_\Sigma|}{2}\ \ge 0.
 \label{eq:gap}
\end{equation}
Equality holds precisely when one branch is weakly limiting in every contributing element.
\end{proposition}
\begin{proof}
Use $2\min(a,b)=a+b-|a-b|$ both locally and after summation. The inequality is the triangle inequality for the signed differences $w_i(c_i-j_i)$. Equality requires all nonzero differences to have the same sign.
\end{proof}

Thus, a component that already exports $C_\Sigma$ and $J_\Sigma$ can also export $D_\Sigma$, enabling the parent component to recover uptake before respiration as $(C_\Sigma+J_\Sigma-D_\Sigma)/2$. Each of the three summaries can be summed over disjoint groups when expressed on the same total basis. The parent component cannot reconstruct $D_\Sigma$ by taking the absolute difference between the two pooled sums. When uptake alone is of interest, only the locally limited total need be passed to the parent component. The three quantities are useful when the reviewer also wishes to quantify the error associated with pooling. The sign in \eqn{eq:gap} does not necessarily apply when rates are recalculated from averaged environmental inputs, with smooth colimitation or with a new diffusion solution.

\subsection{An intervention changes the information required at each scale}\label{sec:intervention}
In an idealized biochemical perturbation, we increase active Rubisco capacity uniformly by a fraction $\varepsilon\ge0$ while holding local chloroplastic \co{}, temperature, electron transport, respiration and geometry constant. According to \eqn{eq:fvcb}, $c_i$ then becomes $(1+\varepsilon)c_i$. This calculation isolates the direct effect of the change in capacity prior to stomatal, nitrogen, acclimation or source--sink feedbacks. The comparison is restricted to positive $c_i$ and nonnegative $j_i$.

\Needspace{11\baselineskip}
\begin{proposition}[A summary for the response to increased capacity]\label{prop:response}
For finitely many elements define $b_i=\max\{0,j_i/c_i-1\}$. The change in uptake is
\begin{equation}
 \Delta U(\varepsilon)=\sum_i w_i c_i\min(\varepsilon,b_i),\qquad
 \Delta U'_+(\varepsilon)=\sum_{i:\,b_i>\varepsilon}w_i c_i .
 \label{eq:threshold}
\end{equation}
For fixed local rates, the complete response curve on $[0,\infty)$ determines, and is determined by, the sum of $w_i c_i$ at each distinct positive switching threshold $b_i$.
\end{proposition}
\begin{proof}
A unit with $j_i\le c_i$ has no gain. Otherwise the gain is $\varepsilon c_i$ until the two rates meet, and $j_i-c_i$ thereafter. Summing and taking right derivatives gives \eqn{eq:threshold}. At each positive threshold the drop in slope equals the total weight $w_i c_i$ of the units switching there. Conversely these thresholds and weights reconstruct the first sum. Units with zero gain cannot be recovered from the response alone.
\end{proof}

\term{Representing many cells by one leaf class}
When $c_i>0$ throughout a class and the ratio $j_i/c_i$ is the same for all elements, a single pair of area-based rates represents the class for every increase in capacity. All elements then switch together, and the minimum can be taken after summation within the class. A common limitation at the current capacity is a weaker condition. For example, two Rubisco-limited cells may switch at different increases in capacity. With two distinct positive thresholds, the slope of the combined gain changes twice, whereas that for a single pair of potentials can change at most once. Thus, the class boundaries used for baseline assimilation may have to be changed when the effect of altered enzyme activity is examined.

Each leaf class in Table~\ref{tab:change} is constructed to be internally homogeneous. The rates are expressed per unit leaf area, and the leaf areas are used as weights. With this change of basis, the reviewer can check separately the conversion from active volume in \eqn{eq:weight} and the subsequent pairing of the two rates within each class.

\begin{table}[!htb]
\centering
\caption{Two hypothetical canopies with equal baseline assimilation and different responses to an identical perturbation. Each of three leaf classes represents 1 m$^2$ of foliage. The two potential rates are in \umol{} \co{} m$^{-2}$ leaf s$^{-1}$. Totals are in \umol{} \co{} s$^{-1}$ before the same respiration term.}\label{tab:change}
\tb
\begin{tabularx}{\linewidth}{@{}Yrr@{}}
\toprule\thd{Quantity}&\thd{Canopy A}&\thd{Canopy B}\\\midrule
Rubisco-limited potentials $c_i$&$(6,10,14)$&$(6,10,14)$\\
RuBP regeneration-limited potentials $j_i$&$(4,12,8)$&$(8,4,12)$\\
Locally limited rates&$(4,10,8)$&$(6,4,12)$\\
Totals $(C_\Sigma,J_\Sigma,D_\Sigma)$&$(30,24,10)$&$(30,24,10)$\\
Baseline uptake&22&22\\
Initial slope $\Delta U'_+(0)$&10&6\\
Uptake at $\varepsilon=0.10$&23&22.6\\
\bottomrule
\end{tabularx}
\end{table}

Both marginal distributions are held constant in Table~\ref{tab:change}. Only one leaf class in each canopy is Rubisco limited. In canopy A, the second class is Rubisco limited, with a rate of 10 and a switching threshold of 0.2, whereas in canopy B, the first class is Rubisco limited, with a rate of 6 and a threshold of $1/3$. Thus, the two canopies can differ in their responses to the intervention even when the baseline measurement, the two histograms, the number of Rubisco-limited classes and the heterogeneity term $D_\Sigma$ are all identical.

\begin{figure}[!htb]
\centering
\includegraphics{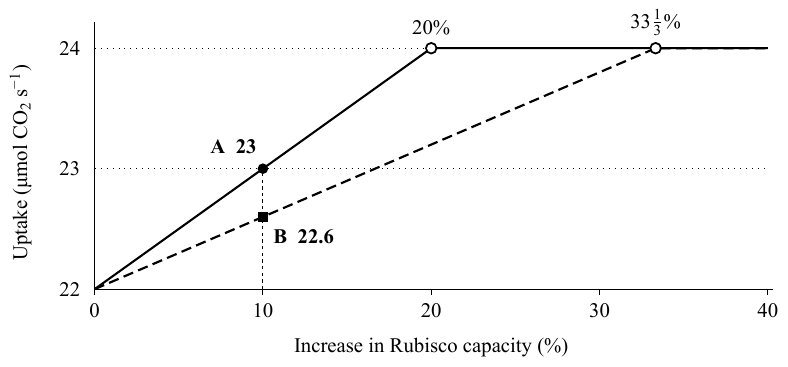}
\caption{Exact response curves for Table~\ref{tab:change} before day respiration. A (solid) and B (dashed) agree at baseline and once both have reached the same plateau. At a 10\% increase their totals differ by 0.4 \umol{} \co{} s$^{-1}$. Open circles mark the change of limiting process. The lines follow \eqn{eq:threshold} directly.}\label{fig:response}
\end{figure}

The responses of the two canopies coincide again when RuBP regeneration limits all leaf classes in both canopies (Figure~\ref{fig:response}). Thus, the difference would remain undetected if the responses were compared only at zero and at a very large increase in capacity. When the response between these extremes is of interest, the scientist can specify a perturbation within this interval prior to code generation.

\FloatBarrier
A scalar sum may suffice for an agent generating a component for baseline uptake. For the initial response, the component requires the weighted sum of $c_i$ over the units in which $c_i<j_i$, or equivalent information. For the complete response curve, the agent can provide a list of positive thresholds and their weights. The lists for cells, leaves and fields can be combined by summing the weights at common thresholds after conversion to the same output basis. If the identity of the responding field is also of interest, the field labels or equivalent information must be retained in the summary. When the intervention alters the local supply of \co{} or light interception, the affected local conditions must be recalculated. We make no claim concerning the adequacy of this summary for such a coupled response.

\FloatBarrier
\section{Which biological interactions change the answer?}\label{sec:interactions}

Local conditions were fixed before aggregation in the photosynthesis calculation. Some of these conditions, however, may change in response to drought or fruit thinning. We used examples from the literature to specify which distinctions a reviewer should be able to recover. Since the plant species and experimental conditions differed among the studies, the use of their parameters in a single crop would require independent evidence for each transfer.

\subsection{Cell signaling acts on more than one timescale}\label{sec:signals}
A decrease in modeled stomatal conductance may result from changes in the number of stomata formed, the aperture of existing pores or the conductance per pore at a given aperture. This distinction determines whether an intervention on a mature leaf has the intended meaning.

In \emph{Arabidopsis}, stomatal development in the epidermis is promoted by STOMAGEN, a peptide derived from the mesophyll~\cite{kondo}. STOMAGEN competes with EPF2 for receptor binding~\cite{lee}. In rice lines with altered \emph{EPFL10}, stomatal density was about 80\% of that in the wild type, while stomatal conductance did not decrease correspondingly under the conditions reported~\cite{karavolias}. Thus, a fixed proportionality between stomatal density and conductance would be an additional physiological assumption.

For example, in a leaf patch with one exposed stomatal surface and identical pores in parallel, stomatal conductance per unit area at a common driving gradient can be expressed as follows when cuticular and boundary-layer pathways are excluded.
\begin{equation}
                 g_s=\nu\,g_{\rm pore}.
                 \label{eq:pore}
\end{equation}
Here, $\nu$ and $g_{\rm pore}$ denote the number of pores per unit area and the conductance per pore, respectively, for the same gas and gradient. In a given patch of a mature leaf, a short-term change in aperture may alter $g_{\rm pore}$ while $\nu$ remains constant. For two patches with the same $g_s$, if stomatal density in the second is $0.8$ times that in the first, conductance per pore must be $1.25$ times as high. This calculation illustrates compensation without estimating its magnitude in rice. The reviewer must check the developmental window and area basis before interpreting a change in density.

\subsection{An organ signal and a local signal can share an endpoint}
In \emph{Arabidopsis}, Takahashi et al.~\cite{taka} related water deficit in roots to the movement of CLE25 toward the shoot, accumulation of abscisic acid (ABA) in leaves and stomatal closure. In this case, the peptide transported from the root differs from the hormone that accumulates in the leaf. Transport of ABA from the root in place of the peptide would therefore represent a different hypothesis. Sun et al.~\cite{sun} distinguished the guard-cell response from changes in bulk leaf ABA. In their soil-drying experiment, the large increase in bulk foliar ABA occurred after stomatal closure. Shimotohno et al.~\cite{shim} reported that a local CLE5 pathway promoted stomatal closure without stimulating ABA biosynthesis. Thus, these findings provide no basis for assuming that a large increase in bulk leaf ABA is required prior to every stomatal closure event.

One way of checking the program is to follow the signal from its source to the target. In a hypothetical program, let $r_t$, $l_t$ and $z_t$ denote the delivery of a root signal, a local input and an increment in a guard-cell response, respectively. For the two pathways, we use the following illustrative relationship.
\[
 z_t=\alpha r_{t-\delta}+\beta l_t,\qquad \delta\in\{0,1,\ldots\}.
\]
The delay $\delta$ is the number of time steps between delivery and response. Both inputs are dimensionless, $\alpha$ and $\beta$ have the units of $z$, and the initial signal history is specified. In this deliberately linear example, neither the delay nor the additivity of the responses is presented as a measured property of a crop. With both inputs held at one, the pairs $(\alpha,\beta)=(1,0)$ and $(0,1)$ give identical outputs in common response units. If only the delivered root input is reduced to zero for one step at $t_0$, while the local input remains constant, the outputs first differ at $t_0+\delta$. The trace should show signal delivery, the intervening response and the time of the change. When other pathways remain active, complete disappearance of closure would be inappropriate as a universal test. In a living plant, attribution of the response to a particular pathway requires physiological evidence in addition to this check of the program.

\subsection{Competing organs and the path taken by carbon}
In MuSCA, carbon is distributed between sources and sinks on static apple tree structures. Predicted fruit growth depends on the scale of representation and the assumed resistance to transport~\cite{musca}. The difference in predicted fruit growth between two such calculations reflects a comparison of model resolutions. In an experiment with isolated fruit-bearing apple branches, Ba\"iram et al.~\cite{bairam} detected no effect of the distance to the nearest source leaf on fruit dry mass at harvest over the distances tested. In another experiment with apple, floral induction and fruit growth differed in their spatial dependence~\cite{bel}. These findings suggest that the connections for assimilate movement and for transmission of a developmental signal should be specified separately.

For a given interval, let $s_i$ denote the carbon available for export from source $i$, $d_j$ the carbon demand of sink $j$ and $f_{ij}$ a nonnegative transfer, all expressed in g C. With no transport loss and $f_{ij}=0$ for a forbidden path, feasibility requires
\begin{equation}
             \sum_j f_{ij}\le s_i,\qquad \sum_i f_{ij}\le d_j .
             \label{eq:sink}
\end{equation}
In this example, unexported carbon remains at the source, and the increase in the receiving stock equals the loss from the source. A change in sink dry mass requires further assumptions concerning respiration costs and composition. Distance may affect the transport law, but these inequalities do not determine the law from distance.

Consider two leaves with 1 g C each and two fruits each able to receive 2 g C. In both models, each leaf divides its supply equally among reachable active fruits and retains it when none is reachable. Each leaf can supply only its own fruit in the first model and both fruits in the second. Initially, each fruit receives 1 g C in both models. In a separate calculation, with the same initial supplies and the demand of the second fruit set to zero, the first fruit receives 1 or 2 g C in the first and second models, respectively. In the first model, 1 g C remains in the second leaf. Although fruit thinning could alter carbon export, photosynthesis and demand, these responses are held constant in the calculation to isolate the effect of connectivity.

\subsection{Climate forcing, soil water and the plant water balance}\label{sec:water}
Leaf temperature and water status may vary with radiation, air temperature, humidity and wind even when weather conditions measured above the canopy are prescribed. Tuzet et al.~\cite{tuzet} coupled photosynthesis, stomatal conductance, transpiration and water transport. In the hydraulic formulation of their wheat model, Nguyen et al.~\cite{nguyen} coupled the soil water balance, root growth and hydraulic control of stomata, thereby allowing crop growth to modify subsequent water uptake. Thus, rainfall can be treated as an external input while retaining feedback between the crop and the soil. A claim about crop-induced changes in within-canopy humidity would additionally require updating humidity or providing an independently justified response.

For a given ground area, all water volumes are expressed in liters over the same interval. Let $W$ denote soil water, $H_i$ water stored in plant $i$, $I$ water entering the soil, $E_s$ soil evaporation, $D_w$ drainage, $u_i$ root uptake and $T_i$ transpiration. We take $I$ to be the amount entering the soil after interception and runoff. Lateral exchange and other losses are excluded. Thus,
\begin{align}
 \Delta W &= I-E_s-D_w-\sum_i u_i, & \Delta H_i&=u_i-T_i,\label{eq:water}\\
 \Delta(W+\textstyle\sum_i H_i)&= I-E_s-D_w-\sum_i T_i .&&\label{eq:wholewater}
\end{align}
Water uptake enters the soil and plant water balances with opposite signs and thus cancels in the combined balance. Subtracting both uptake and transpiration from soil water would count an internal withdrawal twice. Under these assumptions, a tree taking up 2~L and transpiring 1.5~L gains 0.5~L of stored water. Equating uptake with transpiration would eliminate this change in storage.

The specification must also include the uptake and transpiration laws to close a given calculation. In a supply-limited step, for example, the program may read the opening soil state, jointly allocate water to plants, calculate the associated gas exchange and commit the new water stocks. These stocks must be read at the next step. Simultaneous dependence of uptake and conductance requires a joint solution or an explicitly justified approximation. A prescribed series may suffice when the sole purpose is to use measured gas exchange. The balance equations alone prescribe neither choice.

\subsection{Microbial turnover can be invisible in every stock}\label{sec:soil}
The exchange of carbon and nutrients can alter the environment experienced by roots. A tracer study in wheat showed rapid uptake of glutamate-derived nitrogen by bacteria and suggested that subsequent release of ammonium made nitrogen available to the plants~\cite{jones}. In a field study with wheat, isotope labeling and pool dilution were used together to examine nitrogen partitioning between plants and microorganisms and gross nitrogen transformations under warming and contrasting management~\cite{hao}. These studies suggest distinguishing net changes from gross exchange. Neither study establishes an invariant priority for nitrogen uptake by microorganisms or plants.

The Jena Soil Model accounts for microbial acquisition of nutrients and plant competition for nutrients. The model was evaluated at a beech forest site, with root biomass prescribed by a separate model~\cite{jsm}. For a horticultural crop, microbial and plant pools can likewise be distinguished, although the rates and feedbacks require separate justification. Prescribed root biomass cannot respond to a change in the allocation rule unless the model provides for this connection.

In a simplified closed system, let $(S,B,P)$ denote the amounts of mineral, microbial and plant nitrogen, respectively, in g N. During a given interval, $m$ denotes release from the microbial pool, $i$ immobilization and $u$ plant uptake. Since only the opening pools are available for transfer in this example, $0\le m\le B$ and $i,u\ge0$, $i+u\le S$. The changes in these amounts are given by
\begin{equation}
             (\Delta S,\Delta B,\Delta P)=(m-i-u,\ i-m,\ u).
             \label{eq:microbe}
\end{equation}
From $(5,3,0)$, both $(m,i,u)=(0,0,2)$ and $(1,1,2)$ give the same final amounts of $(3,3,2)$ in all three pools. Adding the same feasible amount to both $m$ and $i$ leaves the update unchanged. In this restricted system, recording either gross transfer allows the other to be recovered from $\Delta B$. This information is lost when the agent reports only net mineralization. A flux record establishes what the program calculated. Estimation of gross rates in soil would require independent tracer evidence and an observation model. Organic inputs, losses and other transformations are deliberately excluded from this three-pool example.

\subsection{A check that crosses the soil--plant boundary}\label{sec:join}
\begin{figure}[!htb]
\centering
\includegraphics{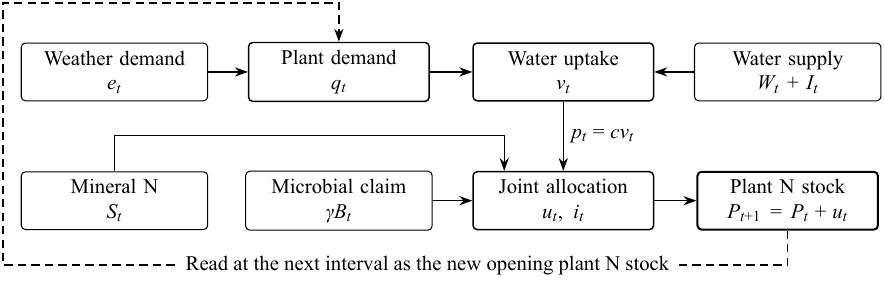}
\caption{The feedback tested in Table~\ref{tab:joined}. Solid arrows indicate which inputs a calculation reads. The dashed arrow crosses a time boundary. The soil and microbial stock updates are omitted here to isolate the path from plant N to the next water demand.}\label{fig:join}
\end{figure}

Separate water and nitrogen balances cannot indicate whether the program uses the updated plant state to calculate subsequent demand. We combined the two balances in an example that can be checked by hand (Figure~\ref{fig:join}). The numerical laws and constants are illustrative assumptions chosen to distinguish the calculations and have no fitted crop interpretation.

For one plant and one soil volume, let $e_t$ denote weather-driven potential water demand in liters per interval, $P_t$ the plant N stock and $P_*$ a positive reference amount, both in g N. Plant N status affects potential demand through the bounded factor $\min(1,P_t/P_*)$. Water enters before withdrawal. With plant water storage held constant and evaporation and drainage excluded, realized water uptake $v_t$ equals transpiration.
\begin{equation}
 q_t=e_t\min(1,P_t/P_*),\qquad
 v_t=\min(q_t,W_t+I_t),\qquad W_{t+1}=W_t+I_t-v_t.
 \label{eq:feedbackwater}
\end{equation}
Potential plant N acquisition is assumed to be $p_t=c v_t$, with $c$ in g N per liter. Microbial demand and release are given by $b_t=\gamma B_t$ and $m_t=\rho B_t$, respectively, where $\gamma\ge0$ and $0\le\rho\le1$ are interval-specific fractions or multipliers. The opening mineral N stock is allocated simultaneously in proportion to both demands, with release available only after allocation.
\begin{equation}
 \lambda_t=\begin{cases}
   \min\{1,S_t/(p_t+b_t)\},&p_t+b_t>0,\\
   1,&p_t+b_t=0,
   \end{cases}
 \qquad u_t=\lambda_t p_t,\qquad i_t=\lambda_t b_t .
 \label{eq:feedbackn}
\end{equation}
After allocation, \eqn{eq:microbe} is applied once. For nonnegative stocks, inputs and $c$, both updates preserve nonnegativity and the stated balances. If diffusive supply predominated, the assumption that water limits potential N acquisition would have to be reconsidered.

\begin{table}[!htb]
\centering
\caption{A hand calculation of coupled transfers. Both cases start at $W_t=1$ L and $(S_t,B_t,P_t)=(2,1,1)$ g N. Choose $P_*=3$ g N, $c=1$ g N L$^{-1}$, $\gamma=1$, $\rho=0$ and $e_t=e_{t+1}=6$ L. Only the water input differs.}\label{tab:joined}
\tb
\begin{tabularx}{\linewidth}{@{}Yrr@{}}
\toprule
\thd{Quantity}&\thd{No input}&\thd{1 L added}\\\midrule
Opening potential demand $q_t$ (L)&2&2\\
Realized water uptake $v_t$ (L)&1&2\\
Plant and microbial acquisitions $(u_t,i_t)$ (g N)&$(1,1)$&$(4/3,2/3)$\\
Closing soil water (L) and mineral N (g N)&$(0,0)$&$(0,0)$\\
Closing microbial and plant N $(B_{t+1},P_{t+1})$ (g N)&$(2,2)$&$(5/3,7/3)$\\
Next potential demand $q_{t+1}$ (L)&4&$14/3$\\
\bottomrule
\end{tabularx}
\end{table}

At the end of the interval, soil water and mineral N were the same in both calculations in Table~\ref{tab:joined} (Appendix~\ref{app:coupled}). The next potential demand cannot be recovered from these amounts alone. Thus, for this output, the summary fails to satisfy \eqn{eq:closure}. Without additional water, both realized withdrawals in the next interval will be zero. The reviewer must therefore examine potential demand or supply sufficient water to expose it. If the opening plant N stock were carried forward, the model would give 2 L in both cases despite a correct water balance in the first interval.

\FloatBarrier\Needspace{10\baselineskip}
\section{Which root connections must an orchard model retain?}\label{sec:trees}
\subsection{Competition within and across rows}
Light exposure of individual trees in an orchard depends on the position and shape of neighboring crowns. Even at the same total leaf area, the pattern of light interception may vary with row orientation~\cite{hisafe,gro}. Thus, a review of the radiation calculation should specify the spatial units, directions of incident radiation and crown geometry used to determine shading. Of the direct beam intercepted by the first crown, only the transmitted fraction remains in the direct beam reaching the next crown. At the canopy boundary, incoming shortwave energy must be partitioned among absorption, reflection and transmission, with allowance for lateral exchange, if any. The decrease in irradiance of a shaded tree need not be equal to the increase in irradiance of any one neighboring tree.

The spatial relationships involved in belowground competition differ from those involved in competition for light. In older rain-fed jujube plantations, fine roots have been observed midway between rows~\cite{jujube}. The distribution of fine roots alone, however, does not indicate the amount of water taken up by individual trees. Hi-sAFe accounts for root overlap within soil volumes and competition for light, water and nitrogen~\cite{hisafe}, with hydraulic constraints on water uptake. In the present study, we considered the simpler question of whether the responses to a decrease in water demand of a neighboring tree would be retained if a generated program replaced the spatially distributed soil with a common reservoir.

\subsection{A controlled change in demand}\label{sec:experiment}
Let $N$ be a finite set of $n\ge1$ trees. The amount of water available in soil patch $r$ during the interval is $w_r\ge0$ liters, and the trees having access to the patch constitute the nonempty set $S_r\subseteq N$. Permanently inaccessible water is excluded from the target. We assume that no recharge, flow between patches, evaporation or hydraulic redistribution occurs during the interval. The initial water stocks and root access are restored before each check. For a given set of active trees $A\subseteq N$, water uptake by each inactive tree is zero. In this limiting case of strong demand, the demand and transport capacity of each active tree are sufficient for the tree, if active alone, to take up all the water in the patches accessible to it.

In all comparisons, water is allocated simultaneously and equally among the active trees having access to each patch. Water remains in a patch if none of the trees having access to it is active. Water uptake $u_i(A)$ by tree $i$ and total water uptake $Y(A)$ are given by
\begin{equation}
 u_i(A)=\sum_{r:\,i\in S_r\cap A}\frac{w_r}{|S_r\cap A|},
 \qquad Y(A)=\sum_{i\in N}u_i(A)=\sum_{r:\,S_r\cap A\ne\varnothing}w_r .
 \label{eq:access}
\end{equation}
All denominators in the first sum are positive. The last identity follows because the shares of each patch reached by active roots sum to its water volume. Any exhaustive allocation among its active users gives the same total uptake. The individual amounts given below assume equal shares.

\begin{figure}[!htb]
\centering
\includegraphics{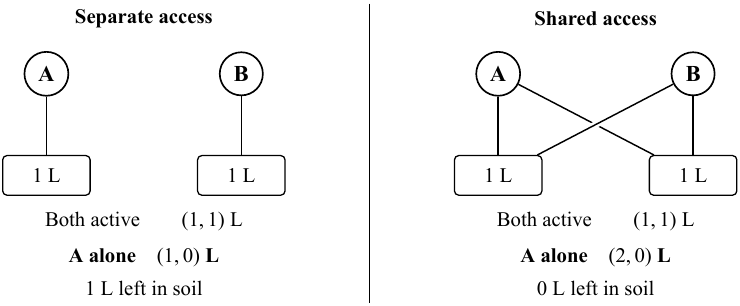}
\caption{Two trees with identical baseline uptake. Lines mark possible access to two soil patches. Both cases use the same transfer rule. After a reset, only the demand of B is set to zero. Each pair reports uptake by A and B, respectively. The stocks shown above the outcomes are the opening stocks.}\label{fig:trees}
\end{figure}

For two trees with an active demand of 2 L each, we consider two soil patches containing 1 L each (Figure~\ref{fig:trees}). Each tree has access to its own patch alone or, in the second model, to both patches. With both trees active, water uptake is $(1,1)$ L in both models, and both patches are depleted. After restoring the initial stocks and setting only the demand of the second tree to zero, uptake by the first tree is 1 L with separate access and 2 L with shared access. Water is conserved in both models. Thus, even a comparison of uptake by each tree and residual water in each patch at baseline would fail to reveal this difference.

In this comparison, only water demand is changed in the model. Felling a tree would also affect light, interception and subsequent root development. A program for orchard thinning must specify which of these changes it represents. The record for the restricted comparison in Appendix~\ref{app:tree} explicitly specifies that the initial water stocks are reset.

\subsection{What the full set of contrasts identifies}\label{sec:coverage}
Soil patches are grouped according to the identities of the trees having access to them. Let $W_S=\sum_{r:S_r=S}w_r$ for each nonempty $S\subseteq N$, with a value of zero assigned to each absent group. Total water uptake in \eqn{eq:access} is a weighted coverage function. In the following proposition, we apply the standard inversion of coverage functions~\cite{coverage} to this problem in crop modeling.

\Needspace{14\baselineskip}
\begin{proposition}[Water accessible to each set of trees]\label{prop:access}
Under the stated reset and exhaustion assumptions, two configurations give the same $Y(A)$ for every $A\subseteq N$ if and only if their $W_S$ agree for every nonempty $S$. These weights also suffice for all individual responses under equal sharing.
\end{proposition}
\begin{proof}
For any deactivated set $B\subseteq N$ the lost total is
\begin{equation}
 L(B)=Y(N)-Y(N\setminus B)
       =\sum_{\varnothing\ne S\subseteq B}W_S .
 \label{eq:loss}
\end{equation}
Only patches whose entire set of users is inactive contribute to the loss. For singletons this gives $W_B$ directly. In increasing order of cardinality, subtract all previously recovered proper-subset weights from $L(B)$ to obtain $W_B$. Conversely \eqn{eq:access} is unchanged when patches with the same access set are merged. Under equal sharing even the denominator for each active user is common to all patches in such a group.
\end{proof}

For two trees, the volume of water accessible to both is $Y(\{1\})+Y(\{2\})-Y(\{1,2\})$, corresponding to 0 and 2 L for separate and shared access, respectively. If the error in each total is bounded by $\eta$, the error in the inferred volume is bounded by $3\eta$. A negative volume beyond this error bound is inconsistent with the assumptions or the readings. Even when the inferred volume is nonnegative, the physical location of the patches cannot be determined from this volume.

\Needspace{12\baselineskip}
\begin{corollary}[Number of total uptake readings]\label{prop:budget}
Suppose at most $d$ of the $n$ trees can reach any patch, with $1\le d\le n$. In the class allowing arbitrary nonnegative volumes for every permitted access set, with unknown overall volume, the minimum number of prespecified exact scalar totals $Y(A)$ needed for all responses is
\[
                        m=\sum_{j=1}^{d}\binom{n}{j}.
\]
\end{corollary}
\begin{proof}
Read $Y(N)$ and $Y(N\setminus B)$ for every nonempty $B$ of size at most $d$ except one chosen set of size $d$. This gives $m$ totals. Equation~\eqref{eq:loss} recovers every included weight because all necessary proper subsets are available. Subtract their sum from $Y(N)$ to recover the omitted weight. For necessity, fewer than $m$ fixed total readings give a linear map on the $m$ unknowns with a nonzero null vector. A small change along this vector from strictly positive weights leaves the readings unchanged. Proposition~\ref{prop:access} implies that some other total must differ.
\end{proof}

The bound refers to the number of total uptake readings in this set of idealized checks. Known stocks, a small fixed set of candidate graphs, or access to the input matrix may considerably reduce the effort required. Without a bound on the number of trees having access to any one patch, $m=2^n-1$. Checking the sharing of two patches alone does not require identification of all access relations on a farm.

\subsection{Why an individual record can still miss an interaction}
In the example with four trees, the total water supply is 4 L. All four trees have access to the entire supply in the first configuration, whereas each of four 1 L patches is accessible to a different group of three trees in the second. Each active tree has an uptake capacity of 4 L. With at least two trees active, each patch has an active user in both configurations. Owing to symmetry within the active set, water uptake by each active tree is $4/|A|$ L in both cases. When only one tree is active, however, uptake is 4 L in the first configuration and 3 L in the second. Thus, individual uptake records for all combinations of two or more active trees fail to reveal the difference in uptake by a single active tree. For $n\ge3$ trees, the construction is the same. We compare $n$ unit patches, each inaccessible to a different tree, with $n$ units accessible to all trees.

The inversion presumes complete withdrawal from each patch reached by active roots in each reset test. For example, if two trees share 2 L of water and demand is limited to 0.5 L per tree, each tree could take up 0.5 L whether active alone or together with the other tree. The contrast among the three totals would be zero despite complete overlap. Hydraulic resistance, redistribution, and changes in uptake capacity may also invalidate the inference. In a coupled orchard model, the check is conditional on the specified subcomponent. Agreement with the expected values cannot establish how much water real trees share.

\FloatBarrier
\section{Developmental time and resource allocation}\label{sec:time}
\subsection{Garlic development separates provenance from computation}\label{sec:garlic}
\term{The trait behind an estimate}
Oh et al.~\cite{oh} measured early growth of garlic under contrasting temperatures. Hsiao et al.~\cite{hsiao} fitted a temperature response to biomass accumulation and applied the estimated optimum and ceiling temperatures of $T_o=22.28\,^{\circ}$C and $T_c=34.23\,^{\circ}$C, respectively, to several leaf processes. Describing these temperatures as estimates obtained by fitting the response of leaf initiation directly would change the stated scientific basis of the estimates, although the numerical results would be identical. The card therefore records the measured trait, the fitted response and the assumed transfer separately. No sequence of temperature inputs can distinguish between the two attributions.

\term{Initial and subsequent leaf appearance}
The initial response to storage duration described by Hsiao et al.~\cite{hsiao} and the dynamic adjustment according to leaf rank described by Yun et al.~\cite{yun} differ in origin. With $s_d$ denoting storage duration, $s_m$ its midpoint, $n$ the number of leaves that have appeared, read at the beginning of the day, and $N_g$ the leaf rank at convergence, the two steps are expressed as
\begin{equation}
 r_0=\frac{r_\infty}{1+\exp[-k(s_d-s_m)]},\qquad
 r(n)=r_0+(r_\infty/2-r_0)\frac{\min(n,N_g)}{N_g}.
 \label{eq:storage}
\end{equation}
Here, $r_\infty$ is the asymptote of the storage response. Yun et al.~\cite{yun} reported a default value of $N_g=10$ and a value of $k=0.0256$ d$^{-1}$. When storage duration is expressed in units of time, the exponent must be dimensionless. Thus, conversion of storage duration from days to hours requires division of the numerical value of $k$ by 24. If time is expressed as a count of days, this convention must be specified.

At $s_d=s_m$, the rate is the same at all leaf ranks with or without adjustment for rank. However, when $k,r_\infty>0$, $s_d\ne s_m$ and $n=N_g>0$, the adjusted maximum rate is $r_\infty/2$, whereas the unadjusted rate differs from this value. A check of the whole-plant implementation also requires a reachable state in which leaf appearance is enabled and the thermal response is positive. Leaf tip appearance and the initiation of leaf primordia considered below are distinct processes.

\term{Temperature aggregation}
For leaf initiation, we use the normalized temperature function~\cite{yan,hsiao} with a base temperature of $T_b=0\,^{\circ}$C,
\begin{equation}
 f(T)=\left(\frac{T-T_b}{T_o-T_b}\right)^a\frac{T_c-T}{T_c-T_o},
 \qquad a=\frac{T_o-T_b}{T_c-T_o},\qquad T_b<T<T_c ,
 \label{eq:beta}
\end{equation}
and set $f=0$ outside this interval. Within the interval, the logarithmic derivative, $a/(T-T_b)-1/(T_c-T)$, changes sign at $T_o$, the only temperature at which the function attains its maximum, $f(T_o)=1$. For twelve hours each at $T_o-\delta$ and $T_o+\delta$, where $0<\delta<\min(T_o-T_b,T_c-T_o)$,
\begin{equation}
           0<\tfrac12[f(T_o-\delta)+f(T_o+\delta)]< f(T_o)=1 .
 \label{eq:temperature}
\end{equation}
The effect of time aggregation on a nonlinear temperature response has been established~\cite{parent}. The two temperatures chosen here allow a strict comparison of the two orders of calculation without an assumption of global concavity. At a constant temperature throughout the day, the two orders cannot be distinguished. In the following example, the daily component uses the mean of the 24 hourly responses. Both this reduction and the event convention were chosen explicitly for the example.

\subsection{How long must the model retain fractional development?}\label{sec:horizon}
Let $n_0$ denote the integer number of primordia at planting, $I_t$ the continuous progress since planting, initially zero, and $N_t=n_0+\lfloor I_t\rfloor$ the whole count. During ten days at the optimum temperature before any transition, retention of fractional progress adds $\lfloor10\times0.1003\rfloor=1$ primordium, whereas daily truncation adds $10\lfloor0.1003\rfloor=0$. The counts are identical through the ninth day. During active initiation, the daily increment is $d_t=b\,\overline{f(T)}_t$, where $b=0.1003$ is the maximum increment per day~\cite{hsiao}. Further increments cease at the transition. In one exact implementation, $m_t=\lfloor I_t\rfloor$ and $\rho_t=I_t-m_t$ are stored separately. With $k_t=\lfloor \rho_t+d_t\rfloor$, the corresponding updates are
\[
          m_{t+1}=m_t+k_t,\qquad \rho_{t+1}=\rho_t+d_t-k_t.
\]
Since $m_{t+1}+\rho_{t+1}=m_t+\rho_t+d_t$ and $0\le\rho_{t+1}<1$, the map $\alpha(m,\rho)=m+\rho$ satisfies \eqn{eq:step} for the accumulator. When both versions use the same event flag and increment, the readings also satisfy \eqn{eq:trace}. Although the reported counts initially agree, resetting $\rho$ to zero after each step violates the state relation on the first day with a fractional increment.

\Needspace{9\baselineskip}
\begin{proposition}[Finite horizon for distinguishable progress]\label{prop:horizon}
Suppose every sequence of $h\ge1$ active daily increments in $[0,b]$ is admissible. Consider two states with equal whole counts and remainders $0\le\rho<\rho'<1$. Some common continuation distinguishes their reported counts within $h$ days if and only if
\begin{equation}
                          \rho'+hb\ge1 .\label{eq:horizon}
\end{equation}
\end{proposition}
\begin{proof}
If $\rho'+hb<1$, even the larger remainder cannot reach the next integer. Otherwise apply the common increment $(1-\rho')/h$ on each day. It is in $[0,b]$. At day $h$ the larger remainder reaches the next integer and the smaller falls short.
\end{proof}

For the following day alone, all remainders less than $0.8997$ give the same whole count for every admissible input. Over ten active days, $10b=1.003$, and each pair of distinct remainders can be distinguished. In this idealized component, each starting remainder can be attained on the same date by applying ten preceding active increments of $\rho/10$ from an initial value of zero. All the required rates are attainable because \eqn{eq:beta} is continuous between the base and optimum temperatures. These results apply to the admissible inputs of the component. Under field conditions, weather, planting date and photoperiod may further restrict these inputs.

Thus, for the ten-day question, an exact state encoding must distinguish all remainders for a given whole count when no other history is available. This requirement leaves the choice of storage representation open. The current integer count alone requires no such additional information. The information to be retained by the model therefore depends on the time horizon.

\subsection{A two-day check identifies eight calculation procedures}\label{sec:eight}
The garlic model uses a photoperiod threshold of 12 hours for the reproductive transition~\cite{hsiao}. The physiological event associated with this threshold must be specified precisely. In garlic, meristem transition has been distinguished experimentally from subsequent scape elongation~\cite{kam}. In the present example, the transition stops the initiation of primordia, and we assume that the date on which the chosen trigger is satisfied has already been identified. The daily schedule determines whether the effect is applied at the beginning or end of that day.

The eight candidate procedures result from three binary choices. Temperature responses can be averaged, or the response can be calculated at the mean temperature. The fractional accumulator can be retained or truncated at each commit. Initiation can cease at the beginning or end of the first qualifying date. All eight procedures use the same rate equation and initial state. In the four procedures with daily truncation, each daily increment is less than one. With an integer initial count, the reported count remains $n_0$ indefinitely, and the event flags at the close of each day agree. Thus, these four procedures cannot be distinguished by any observations of the two outputs alone.

\begin{table}[htbp]
\caption{A common two-day input and three readings distinguish all eight candidates. Here $d$ is the increment after the event mask and before any truncation. On day 1 the two temperatures last 12 hours each, $\delta=2\,^{\circ}$C and $a_1=b[f(T_o-\delta)+f(T_o+\delta)]/2$.}\label{tab:read}
\centering\tb
\begin{tabularx}{\linewidth}{@{}L{.24\linewidth}L{.225\linewidth}Y@{}}
\toprule
\thd{Input and event}&\thd{Reading}&\thd{Answers separated}\\\midrule
Day 1, $T_o\pm\delta$, active & $d_1$ before commit & $a_1$ for the mean of the responses, $b$ for the response at the mean. By \eqn{eq:temperature}, $0<a_1<b$.\\
Day 1, same input & Committed progress & $d_1$ if retained, zero if truncated.\\
Day 2, $T_o$, first trigger & $d_2$ before commit & Zero for an opening stop, $b$ for a closing stop.\\
\bottomrule
\end{tabularx}
\end{table}

With $I=0$ initially and initiation enabled, each row of Table~\ref{tab:read} identifies one choice independently of the other two. If the first reading is omitted, daily truncation masks the aggregation rule. If the second reading is omitted, both retention choices give identical values for the remaining readings. If the third reading is omitted, the two event conventions agree on the first day. Thus, the three readings are inclusion-minimal within this set of available readings. With the same reset, the readings for a single day cannot distinguish all eight procedures. In the absence of a trigger, the two event rules agree, whereas in its presence, a stop at the beginning of the day masks the choices of temperature aggregation and retention. Direct inspection of the expression tree with other instruments would change the evidence available.

\subsection{Nitrogen competition and the number of records}\label{sec:nitrogen}
Allocation of a common soil resource varies among crop models. Adam et al.~\cite{nitrogen} compared resource sharing among intercropping models, including differences in priority. To examine the information required to distinguish allocation rules, we consider two hypothetical crops, each with a demand of 4 and with a common supply of 5, expressed in g N m$^{-2}$ for one day. Both crops have access to the entire pool, with no other inputs or losses. Priority is an illustrative hypothesis in this example. Nitrogen uptake by the two crops is $(4,1)$ when the first crop has priority, $(1,4)$ when the second crop has priority and $(2.5,2.5)$ when nitrogen is allocated in proportion to demand. Although the nitrogen balance closes in all three cases, uptake by the first crop alone distinguishes the three rules. With a supply of 8 or more, however, the amounts taken up by both crops are identical across the three rules. Thus, a shortage is required to activate the priority rule.

Under the same assumptions, the example also applies to the distribution of a fixed nitrogen supply among organs. The following one-step form of a row-space condition relates the number of records required to the target of review. Related results have been reported for functional observability and metabolic flux accounting~\cite{montanari,flux}.

\Needspace{14\baselineskip}
\begin{proposition}[Linear records under a fixed total]\label{prop:nitrogen}
Let $d_i>0$ denote the demands of $k$ sinks and $0<B<\sum_i d_i$. Allow all allocations in
\[
       \mathcal X_B=\{x\in\mathbb R^k:0\le x_i\le d_i,\ \mathbf 1^\top x=B\}.
\]
Suppose the exact record $Ax$ includes the total as one row. It determines the target $Lx$ on $\mathcal X_B$ if and only if
\begin{equation}
       \ker A\subseteq \ker L
       \quad\Longleftrightarrow\quad
       \operatorname{rank}\begin{pmatrix}A\\L\end{pmatrix}
                       =\operatorname{rank}(A).
       \label{eq:rank}
\end{equation}
\end{proposition}
\begin{proof}
Equal records give $x-x'\in\ker A$. Inclusion gives equal targets. If inclusion fails, choose $v\in\ker A$ with $Lv\ne0$. Since $A$ contains the total row, $\mathbf1^\top v=0$. The vector $x^*=Bd/(\sum_i d_i)$ lies strictly between its componentwise bounds. For sufficiently small $\eta>0$, $x^*\pm\eta v$ are feasible with identical records and different targets. The rank condition follows by taking orthogonal complements.
\end{proof}

For full recovery of the allocation, $L$ is the identity. At least $k-1$ independent scalar linear records are required in addition to the total, and the amounts taken up by the first $k-1$ sinks are sufficient. Fewer records may be required for a small set of candidate rules, in the presence of other binding constraints or for a narrower target. Recovery of a single allocation does not establish which rule would apply to another input.

\FloatBarrier
\section{Discussion and conclusions}\label{sec:discussion}
\subsection{The scientific question determines the resolution}
The choice of spatial resolution for an orchard model depends on the management question. In the example in Section~\ref{sec:trees}, the amount of water accessible to active roots is sufficient to calculate current total uptake. When the set of trees taking up water is changed, however, the predicted response may depend on which trees have access to each shared volume of water. Under the restricted allocation rule, grouping soil patches by the identities of these trees is exact. The same grouping would require separate justification for root pruning, changes in hydraulic resistance, or redistribution of water among patches.

Similarly, the information required to retain an interaction involving a peptide depends on the response of interest. To determine whether transport of a particular peptide to the leaf was explicitly represented, the pathway must be traceable. If only the response of leaf conductance to a prescribed set of perturbations is of interest, a reduced relationship may be used, provided that the outputs agree over the intended domain. Agreement in leaf conductance under these conditions provides no evidence that a particular pathway operates in the field.

The respective roles of the scientist, the coding agent, and the checker are summarized in Table~\ref{tab:questions}. For each question, the scientist specifies the distinction to be made, the agent is given a specific formulation to implement, and the checker is provided with a criterion that can be evaluated independently. These distinctions and criteria remain useful when the source language or numerical method is changed.
\begin{table}[!htbp]
\centering
\caption{Review questions derived from the biological examples. Each condition is scoped to the alternatives and assumptions in Sections~\ref{sec:cases}--\ref{sec:time}.}\label{tab:questions}
\tb
\begin{tabularx}{\linewidth}{@{}L{.26\linewidth}YY@{}}
\toprule
\thd{Scientific question}&\thd{What the scientist must see}&\thd{What to check independently}\\\midrule
Do trees draw on a common source? & Roots with access to each patch, allocation rule and volume left in the soil. & Reset the initial state, reduce a neighbor's demand and retain identities.\\\addlinespace[3pt]
Does stomatal closure identify the signal? & Signal origin, receiver, competing routes and times of observation. & Disable one route in the model and inspect its immediate target as well as aperture.\\\addlinespace[3pt]
How rapidly is nitrogen exchanged? & Gross release, immobilization and plant uptake in a common interval. & Compare gross amounts in two cases with identical changes in all stocks.\\\addlinespace[3pt]
Which trait supplied a coefficient? & Fitted trait, applied trait, source location and transfer assumption. & Compare the stated traits with the original study. Output values cannot settle attribution.\\\addlinespace[3pt]
How much carbon is assimilated now? & Local limitation, respiration boundary, leaf area and field weights. & Reconstruct the baseline from local totals or from $C_\Sigma,J_\Sigma,D_\Sigma$. Change the relative area of two fields.\\\addlinespace[3pt]
What changes if Rubisco capacity increases? & Conditions held fixed and the distribution of switching thresholds. & Interchange the local pairings in Table~\ref{tab:change} and compare changes in uptake.\\\addlinespace[3pt]
When can another primordium be counted? & Continuous progress, horizon and the instant initiation stops. & Give a common continuation to two states with equal integer counts.\\\addlinespace[3pt]
Which species acquires nitrogen? & Demand, shared supply, priority and species uptake. & Inspect uptake during shortage and compare with a nonbinding case.\\
\bottomrule
\end{tabularx}
\end{table}

\subsection{How to use the specification in model development}
In the three component records proposed in the appendices, the operations are defined by the equations and the accompanying reading rules. Although the individual fields can be identified with a JSON parser, the definitions and independent checks are needed to translate the records into a program. A brief description may suffice for the initial version of a card. The scientist specifies the target, describes one acceptable rule, and identifies a plausible alternative that would alter the interpretation. The agent is then asked to indicate which definition differs, which variables would change, and which record would reveal the difference. The reviewer checks the proposed case for distinguishing the two alternatives against the equations. If a row of the evidence matrix remains empty, increasing the number of runs with the same uninformative outputs cannot resolve the difference.

Records for carbon uptake, competition for water, and the coupled update of water and nitrogen are given in Appendices~\ref{app:card}--\ref{app:coupled}, respectively. An existing leaf component can provide this information without requiring the use of a particular file format throughout the modeling framework. For example, the support of each port and the question preserved by each output could be recorded in a Crop2ML component. In Cropbox, a modeler could link a named state and its update to the corresponding entry. Implementation of either proposed interface would require examining how the framework schedules, aggregates, and reports values.

We constructed an example of a possible error in translating the specification in Appendix~\ref{app:tree}. A coding agent might replace the denominator $|S_r\cap A|$ with $|A|$ and distribute the water in each patch among all active trees whenever $A$ is nonempty. In this case, water is conserved and the order of the input rows has no effect on the results. The program passes both baseline tests and the test in which only A is active and both trees have access to both patches. However, when only A is active and access is separate, water is also withdrawn from the patch inaccessible to A. Failure in this case alone indicates to the reviewer that the restriction on access has been omitted. The agent can propose a correction, while the human reviewer determines whether the original assumption regarding access remains consistent with the intended experiment.

In the case of competition for soil nitrogen, a distinction should be made between \emph{biological priority} and \emph{computational ordering}. Assigning one crop first access to soil nitrogen represents a hypothesis regarding competition, whereas the order in which independent demands are calculated may be chosen for numerical convenience. If updating the shared supply during these calculations changes the realized uptake, the order of calculation has introduced a biological hypothesis. Such a change should be detectable by tracing the calculation from the code back to the specification.

\subsection{Limits and empirical questions}
The fidelity of a translation can be assessed only in relation to the specification. Even a model that conforms fully to the specification may use an incorrect trait, describe the temperature response inappropriately, or omit a source of stress. The distribution of switching thresholds in Proposition~\ref{prop:response} applies to a direct perturbation under fixed local conditions. Changes in the canopy, however, may alter light distribution, plant water relations, and nitrogen allocation. To infer the effects on yield, these feedbacks would have to be closed and the resulting predictions evaluated against observations. When the timing of a management practice is of interest, errors in the predicted dates must be evaluated directly.

The formal analysis is restricted to deterministic steps, with a specified solution rule for coupled components. Stochastic transitions, adaptive changes in the mesh, organ birth and death, and asynchronous clocks may require more general notions of correspondence. Although exact comparisons were made in the examples, practical applications require tolerances appropriate to the biological question, estimates of error propagation, and explicit checks near the points at which a switch occurs. The statistics retained in a model may not be directly measurable under field conditions.

Three questions remain to be examined empirically. The first is whether, given the same scientific evidence, coding agents preserve the required distinctions more frequently when a structured card is used. The second is whether independent crop scientists can identify an omitted state or a change in scale from the review document within acceptable limits of time and error rate. The third is whether models conforming to an approved card improve the intended prediction or decision when only the inputs available at the time of use are supplied. A different comparison is required for each question. Agreement with a reference program addresses only part of the first question.

\subsection{Conclusion}
In conclusion, a shared specification makes a biological interaction traceable when the scientist can identify the assumption, derive its consequences, and check them independently in the generated program. In the orchard example, water uptake by each tree under the initial conditions alone was insufficient to determine the response to a change in demand. The record must identify the shared water supply or preserve an equivalent response to the specified change in demand. In leaves, the information required to determine the response to a change in Rubisco capacity differs from that required to calculate current assimilation. These examples provide a practical criterion for determining whether a simplification made by generative AI is acceptable for the intended use of the model.

\medskip
\begingroup\small
\term{Funding}
This research was supported by the Anchor Program through the Gwangju Anchor Center, funded by the Ministry of Education and Jeonnam-Gwangju Special Metropolitan City, Republic of Korea (grant 2026-anchor-05-011).
This work was carried out with the support of the \emph{Cooperative Research Program for Agriculture Science and Technology Development} (Project No.\ RS-2026-25520049), Rural Development Administration, Republic of Korea.

\term{Competing interests}
The author declares no competing interests.

\term{Data and code availability}
The numerical examples are analytical constructions. All inputs, equations and derivations required to reproduce them are given in the text and Appendices~\ref{app:card}--\ref{app:coupled}. No new field observations, trained models or crop simulations are reported.

\term{Use of generative AI}
The author set the research questions and physiological scope. ChatGPT and Codex (OpenAI) assisted with literature searches, drafting, and arithmetic checking of the worked examples, and typesetting. The author is responsible for the scientific claims and interpretation.

\endgroup
\clearpage
\begingroup
\small\raggedright
\pdfbookmark[1]{References}{references}

\endgroup

\clearpage
\appendix
\section{Two views of a photosynthesis component}\label{app:card}
In the following record, the two potential assimilation rates are paired after conversion to a common leaf-area basis. Thus, the reviewer can check the aggregation of the rates without implementing a diffusion model. The alternatives in Table~\ref{tab:change} are accepted by this component. The calculation is restricted to the direct change in assimilation under fixed conditions, assuming homogeneity within each class. The proposed record awaits scientific review.

\subsection*{Machine-readable record}
\lstset{
  basicstyle=\ttfamily\footnotesize,columns=fullflexible,
  keepspaces=true,showstringspaces=false,breaklines=false,
  frame=single,framerule=.4pt,rulecolor=\color{black},
  framesep=5pt,xleftmargin=6pt,xrightmargin=6pt,
  aboveskip=5pt,belowskip=5pt
}
\begin{lstlisting}
{
  "id": "leaf.assimilation", "version": 1, "status": "proposed",
  "purpose": {
    "questions": ["baseline", "direct_gain"],
    "criterion": "exact for finite paired classes at a single instant",
    "domain": "C3, two limitations, positive c, nonnegative j",
    "fixed": ["CO2_at_chloroplast", "J", "temperature", "area", "respiration"]
  },
  "mechanism": {
    "axis": "leaf_class_id", "within_class": "homogeneous potentials",
    "inputs": {"c": "umol CO2 m-2_leaf s-1", "j": "umol CO2 m-2_leaf s-1",
               "w": "m2_leaf", "R": "umol CO2 s-1", "eps": "1"},
    "constraints": ["finite", "unique equal keys for c,j,w", "c > 0",
                    "j >= 0", "w > 0", "eps >= 0", "R >= 0"],
    "rates": "paired CO2 potentials before day respiration"
  },
  "procedure": [
    ["a", ["min", "c", "j"]],
    ["p", ["min", ["mul", ["add", 1, "eps"], "c"], "j"]],
    ["baseline", ["sub", ["sum", ["mul", "w", "a"]], "R"]],
    ["direct_gain", ["sum", ["mul", "w", ["sub", "p", "a"]]]]
  ],
  "evidence": {
    "kinetic_basis": "10.1007/BF00386231",
    "local_minimum": "10.1111/j.1365-3040.1997.00094.x, Table 1",
    "intervention": "analytical assumption in this paper",
    "inspect": ["leaf_class_id", "a", "p", "w", "baseline", "direct_gain"]
  }
}
\end{lstlisting}

\subsection*{Scientist's reading rule}
A class identifier joins the two potentials and its area. Reject missing, repeated or inconsistent identifiers. All scalars are finite. $R$ is a nonnegative total respiration rate for the foliage in these classes. The operators \id{min}, \id{mul}, \id{add} and \id{sub} act by matching class, broadcasting scalars. Only \id{sum} removes the class index. Evaluate the assignments in order. Both outputs use~\umol{}~\co{}~s$^{-1}$.

When each of the three areas is set to one and $\varepsilon=0.10$, the reviewer should obtain $22-R$ in both cases, with respective gains of 1 and 0.6. In a second check, both totals must remain unchanged when the identifiers and their associated values are permuted together. Reassignment of the $j$ values alone, however, may alter the gain. Sorting $c$ and $j$ independently preserves both marginal distributions but destroys the pairing of the two rates. This consequence can be verified without reading the generated program. To determine whether a particular program preserves the identifiers, the reviewer must examine the actual joins or their consequences.

\clearpage
\section{A reviewable specification of competition for water}\label{app:tree}
For each of the two access matrices shown in Figure~\ref{fig:trees}, we examine the response to a change in the demand of B alone. Water volumes are expressed in liters for one interval.

\subsection*{Machine-readable record}
\begin{lstlisting}
{
  "id": "orchard.water", "version": 1, "status": "proposed",
  "purpose": {
    "question": "How much can tree A take when B stops drawing water?",
    "domain": "one interval, fixed access, exhaustive active uptake",
    "criterion": "exact equality for each named tree and patch"
  },
  "mechanism": {
    "trees": ["A", "B"], "patches": ["p", "q"], "unit": "L",
    "water": [1, 1], "active_demand": [2, 2],
    "access_axes": ["tree", "patch"],
    "access": {"separate": [[1, 0], [0, 1]], "shared": [[1, 1], [1, 1]]},
    "boundary": "no other water fluxes",
    "allocation": "equal share among active users of each patch"
  },
  "procedure": [
    "reset all opening stocks for each case",
    "set inactive demands to zero",
    "check active demands cover all individually reachable stocks",
    "form active user sets before any withdrawal",
    "retain a patch with no active user, else divide its stock equally",
    "sum by tree and debit each patch once"
  ],
  "evidence": {
    "basis": "analytical example in this paper",
    "spatial_precedent_only": "10.3390/su11082293",
    "inspect": ["user_sets", "transfers", "uptake", "remaining"],
    "cases": [
      ["separate", ["A", "B"], [1, 1], [0, 0]],
      ["shared",   ["A", "B"], [1, 1], [0, 0]],
      ["separate", ["A"],      [1, 0], [0, 1]],
      ["shared",   ["A"],      [2, 0], [0, 0]]
    ]
  }
}
\end{lstlisting}

\subsection*{Scientist's reading rule}
Read each case as the access key, active identifiers, expected tree uptakes and expected residual stocks in patch order. Check distinct identifiers, dimension agreement, binary access and finite nonnegative stocks. Reject active capacities below the sum of individually reachable stocks. In the third case only A can withdraw and it cannot reach q. In the fourth it reaches both. The change in A's uptake is 0 or 1 L. In both cases the sum of uptake and residual water is 2 L.

Repeat the calculation after rearranging the input rows and compare the results by identifier. The four cases represent a subset of the actions, whereas Proposition~\ref{prop:access} applies to all active sets. The named operations are defined in \eqn{eq:access}.

\clearpage
\section{A coupled update across two time steps}\label{app:coupled}
An agent may obtain the totals given in Table~\ref{tab:joined} even when the earlier plant state is read for the next interval. The record specifies which state is carried over from one interval to the next. The calculation is provided for review and includes no estimated crop parameters.

\subsection*{Machine-readable record}
\begin{lstlisting}
{
  "id": "plant.soil", "version": 1, "status": "proposed",
  "purpose": {
    "question": "Does irrigation affect next demand through plant N?",
    "domain": "one plant, one patch, constant plant water storage",
    "criterion": "exact fractions for the two reset cases"
  },
  "mechanism": {
    "stocks": {"W": "L", "S": "g N", "B": "g N", "P": "g N"},
    "opening": {"W": 1, "S": 2, "B": 1, "P": 1},
    "forcing_L": {"e": 6, "e_next": 6}, "action_L": "I",
    "constants": {"P_star_gN": 3, "c_gN_per_L": 1, "gamma": 1, "rho": 0},
    "transfers": [["W", "plant", "v"], ["S", "P", "u"],
                  ["S", "B", "i"], ["B", "S", "m"]],
    "boundary": [["irrigation", "W", "I"], ["plant", "air", "v"]],
    "access": {"S": ["plant", "microbes"]},
    "regulation": [["P", "q"], ["v", "p"], ["P_next", "q_next"]]
  },
  "procedure": [
    ["opening", "q=e*min(1,P/P_star)", "v=min(q,W+I)"],
    ["requests", "p=c*v", "b=gamma*B", "m=rho*B"],
    ["joint", "f=1 if p+b==0 else min(1,S/(p+b))", "u=f*p", "i=f*b"],
    ["commit", "W_next=W+I-v", "S_next=S+m-i-u",
               "B_next=B+i-m", "P_next=P+u"],
    ["next", "q_next=e_next*min(1,P_next/P_star)"]
  ],
  "evidence": {
    "basis": "analytical assumptions, no fitted rates",
    "columns": ["I","v","u","i","W_next","S_next","B_next","P_next","q_next"],
    "cases": [[0,1,1,1,0,0,2,2,4], [1,2,"4/3","2/3",0,0,"5/3","7/3","14/3"]]
  }
}
\end{lstlisting}

\subsection*{Scientist's reading rule}
Reset the opening state for each row. The expression names $P_*$ and $c$ correspond to the unit-labeled constants. The factor \id{f} is $\lambda_t$. Read fractional strings as exact rational numbers and all transfers as nonnegative amounts over the appropriate interval. Commit the four stocks together. Plant water storage has zero net change. In the second row the new plant N stock is $7/3$ g N, so $6(7/3)/3=14/3$ L. Reading the opening stock would instead give 2 L. The final column checks a request for water before the next supply limit is imposed.

\end{document}